\documentclass[sigconf,nonacm]{acmart}
\renewcommand\footnotetextcopyrightpermission[1]{}
\usepackage{savesym}
\usepackage[T1]{fontenc}
\restoresymbol{TXF}{iint}
\usepackage{amsfonts}
\usepackage{amsmath}
\usepackage{textcomp}
\usepackage{bbding}
\usepackage{xspace}
\usepackage{pifont}
\usepackage[normalem]{ulem}
\usepackage{hyphenat}
\usepackage{algorithm}
\usepackage{algorithmicx}
\usepackage[noend]{algpseudocode}
\usepackage{mathtools}
\usepackage{xspace}
\usepackage{enumitem}
\usepackage{multirow}
\usepackage[skip=3pt]{caption}
\usepackage{subcaption}
\usepackage{tikz}
\usepackage{todonotes}
\usetikzlibrary{positioning,fit,calc,arrows.meta}
\setlist{nosep}

\newif\ifshowcomments
\showcommentstrue
\ifshowcomments
  \newcommand{\hk}[1]{\todo[inline,color=blue!12]{\textbf{Hamza:} #1}}

\else
  \newcommand{\hk}[1]{}

\fi

\usepackage{tikz}
\usetikzlibrary{arrows.meta}
\usepackage{pifont}
\DeclareRobustCommand{\cstep}[1]{\ding{\numexpr181+#1\relax}}
\usepackage{algorithm}
\usepackage[noend]{algpseudocode}
\algnewcommand\algorithmicupon{\textbf{upon}}
\algdef{SE}[UPON]{Upon}{EndUpon}[1]{\algorithmicupon\ #1\ \algorithmicdo}{\algorithmicend\ \algorithmicupon}
\algtext*{EndUpon}

\newcommand{\act}[1]{\textsf{#1}\xspace}
\newcommand{\TORR}{\act{PTO-RR}}
\newcommand{\PERRR}{\act{PER-RR}}
\newcommand{\PERE}{\act{PER-EL}}
\newcommand{\THRRR}{\act{THR-RR}}
\newcommand{\THRE}{\act{THR-EL}}
\newcommand{\TOAW}{\act{PTO-AW}}

\providecommand{\opt}[1]{\textbf{#1}}
\providecommand{\nopt}[1]{\textcolor{gray}{#1}}

\newcommand{\vc}{{\sf view-change}\xspace}
\newcommand{\nv}{{\sf new-view}\xspace}
\newcommand{\rep}{{\sf report}\xspace}
\newcommand{\reps}{{\sf reports}\xspace}

\def\sys{{\sc Taj}\xspace}

\begin{document}
\title{Who Leads Next, and When? \\ Adaptive Leader Management in BFT Data Management Systems}

\author{Muhammad Hamza Khawaja}
\affiliation{%
  \institution{Stony Brook University}
  \country{}}
    \email{mukhawaja@cs.stonybrook.edu}

\author{Arman Babaei}
\affiliation{%
  \institution{Independent Researcher}
  \country{}}
    \email{292.arma@gmail.com}

\author{Gautam Sardana}
\affiliation{%
  \institution{Stony Brook University}
  \country{}}
    \email{gsardana@cs.stonybrook.edu}

\author{Chenyuan Wu}
\affiliation{%
  \institution{City University of Hong Kong}
  \country{}}
\email{chenyuan.wu@cityu.edu.hk}

\author{Mohammad Javad Amiri}
\affiliation{%
  \institution{Stony Brook University}
    \country{}}
\email{amiri@cs.stonybrook.edu}

\fancyhead{}

\begin{abstract}
Distributed data management systems deployed in untrusted environments rely on Byzantine fault-tolerant (BFT) consensus protocols to order transactions. Most of these protocols are leader-based, so their performance depends on two decisions: when to replace the leader, and which replica leads next. Our experiments show that no fixed combination of these decisions performs best across fault conditions and deployments. We present \sys, a system that adapts both decisions at run time. \sys separates leader management from replication behind a narrow interface, so it runs unchanged on different replication protocols. Each replica runs a learning agent, based on a contextual multi-armed bandit, that chooses the next combination from measurements the replicas agree on. Correct replicas thus choose the same combination without a central coordinator, even when Byzantine replicas report false measurements, and switching never compromises safety. In a local-area network, \sys commits 21\% to 288\% more transactions than fixed combinations. In a wide-area network, where all combinations achieve comparable throughput, \sys reduces the latency of the best fixed combination by $50\%$.
\end{abstract}

\maketitle
\section{Introduction}
\label{sec:intro}

Large-scale data management systems rely on fault-tolerant replication to keep data available and consistent when nodes fail~\cite{amiri2020modern,birman1985implementing,moser1999eternal,corbett2013spanner,decandia2007dynamo,bronson2013tao,kallman2008h,baker2011megastore}.
Systems in trusted environments, such as cloud data stores~\cite{corbett2013spanner,decandia2007dynamo,bronson2013tao}, use crash fault-tolerant (CFT) consensus protocols~\cite{lamport2001paxos,ongaro2014search,whittaker2021scaling}. Systems in untrusted environments use Byzantine fault-tolerant (BFT) protocols~\cite{castro1999practical,yin2019hotstuff,arun2022scalable,amiri2024bedrock} to tolerate malicious behavior. Examples include blockchains~\cite{amiri2019caper,amiri2022qanaat,xu2021slimchain,hong2023gridb,kwon2014tendermint,amiri2023saguaro,androulaki2018hyperledger,qi2021bidl,buchnik2020fireledger,gupta2020resilientdb,agrawal2020blockchains}, lock servers~\cite{clement2009making}, certificate authorities~\cite{zhou2002coca}, firewalls~\cite{bessani2008crutial,garcia2016sieveq,sousa2009highly,roeder2010proactive,garcia2013intrusion,yin2003separating}, SCADA systems~\cite{zhou2002secure,babay2019deploying,nogueira2018challenges,kirsch2013survivable}, key-value stores~\cite{goodson2004efficient,hendricks2007low,bessani2013depsky,roeder2010proactive,dobre2013powerstore}, and key management~\cite{malkhi1998secure}.

Like their CFT counterparts, most BFT protocols are leader-based. One replica, the \emph{leader}, proposes the order of transactions, and the other replicas validate and vote on its proposals. This design is simple and makes the common case fast, but every transaction waits on the leader, so the leader determines the performance of the whole system. A leader that is slow or far from the other replicas delays every commit~\cite{berger2019resilient,eischer2018latency}, and a crashed leader stops progress until it is replaced. A malicious leader can do more harm: it can slow its proposals while making just enough progress to avoid replacement~\cite{amir2011prime,clement2009making,aublin2013rbft}, delay or drop some clients' transactions~\cite{clement2009making,stathakopoulou2022solution}, or send conflicting proposals to different replicas~\cite{castro1999practical}. Even a correct leader is at risk: since the leader is known, an external adversary can target it with a denial-of-service (DoS) attack~\cite{giuliari2024empirical}.

The performance of a leader-based protocol therefore depends on two decisions: \emph{when} to replace the current leader, and \emph{which} replica leads next. We call the rule for the first decision the \emph{view-change trigger} and the rule for the second the \emph{leader-selection policy}; a (trigger, policy) pair is a \emph{leader-management action}. Existing protocols replace the leader when progress stalls~\cite{castro1999practical,buchman2018latest}, at regular intervals~\cite{veronese2009spin,chan2020streamlet,yin2019hotstuff}, or when its measured performance falls below an expected level~\cite{clement2009making,amir2011prime,aublin2013rbft}. They choose the next leader in a fixed public order~\cite{castro1999practical}, by the replicas' recent participation or behavior~\cite{cohen2022aware,zhang2021prosecutor}, by predicted consensus latency~\cite{berger2019resilient,eischer2018latency}, or privately at random, so that an adversary cannot predict it~\cite{gilad2017algorand}. Each protocol fixes its action at design time.

No fixed action, however, performs well under all conditions. To show this, we run several existing triggers and policies on the same PBFT replication protocol, so that every difference in performance comes from leader management alone (\S\ref{sec:motivation}). When a malicious leader slows its proposals but stays under the timeout, a trigger that monitors throughput performs best. When network delays exceed the calibrated timeout, this trigger replaces correct leaders before they make progress, and a periodic trigger performs best. When an external adversary attacks whichever replica leads, the trigger must detect the attacked leader and the policy must keep the next leader unpredictable. In a wide-area deployment, the policy must keep the leader close to the other replicas. Getting only one of the two decisions right is not enough: some conditions require the right trigger and the right policy at the same time. The cost of a fixed action is high. Under each fault we test in a local-area network, PBFT's default action (progress timeout, round-robin) keeps only 6--21\% of the best action's throughput. The action with the highest average throughput across these faults keeps only 40\% under a targeted attack, and in the wide-area deployment it more than triples the latency of clients near most replicas, from 5.8\,ms to 20.0\,ms.

Moreover, the conditions of a deployment change over time: network delays vary, replicas crash and recover, and an adversary may start targeting leaders at any moment. An action that is best under one condition can become the bottleneck under the next. Sustaining performance therefore requires choosing both the trigger and the policy at run time, based on the conditions the system currently observes. Prior adaptive BFT systems switch among entire protocols~\cite{wu2025bftbrain,wu2024towardsbft} or transaction processing paradigms~\cite{wu2022adachain,wu2024towards}. Leader management can be adapted at a finer grain: changing the action leaves the replication protocol unchanged, and switching between actions is an ordinary view change.

We present \sys, a system that adapts the leader-management action of a BFT protocol at run time. \sys separates leader management from the replication protocol behind a narrow interface: the replication protocol orders transactions, and a leader-management layer decides when to replace the leader and which replica succeeds it. Any leader-based protocol that provides this interface can use \sys. \sys runs in \emph{generations}. Within a generation, all replicas run the same action. At the end of each generation, the replicas agree on a set of performance reports, and each replica's learning agent uses the agreed reports to choose the action for the next generation. The agent treats this choice as a contextual multi-armed bandit and uses Thompson sampling, so it explores less as it gains experience and explores again when it observes a new condition.

Adapting leader management in a Byzantine setting raises three challenges. First, learning must continue even when a poor action stalls replication. \sys therefore coordinates learning in a separate layer, with its own agreement outside the transaction path, and ends each generation by a timer rather than by a number of committed transactions. Second, Byzantine replicas may report false measurements to mislead the agents. Correct replicas therefore agree on a single set of signed reports and aggregate each measurement with the median, which always lies between values reported by correct replicas. Third, all correct replicas must switch to the same action without voting on it. Every agent is deterministic and uses the same random seed, so agents that receive the same agreed reports choose the same action. Throughout, the safety of the replication protocol holds under every action and across every switch.

This paper makes the following contributions:
\begin{itemize}[leftmargin=1em]
  \item We design \sys, which separates leader management from replication behind a narrow interface and switches actions at run time through ordinary view changes. Its coordination protocol lets correct replicas agree on measurements and choose the same action, even when replication stalls or Byzantine replicas report false measurements. We show that \sys preserves the safety and liveness of the replication protocol.
  \item We design a learning agent based on Thompson sampling with Gaussian processes. It uses features that replicas measure during normal execution, without extra messages, and optimizes throughput and, in wide-area deployments, latency.
  \item We implement and evaluate a prototype of \sys. In a local-area network with changing conditions, \sys commits 21\% to 288\% more transactions than the fixed actions. In a wide-area network, where \sys and the best fixed actions achieve comparable throughput, \sys halves their mean latency.
\end{itemize}

\section{Background and Motivation}
\label{sec:motivation}

\begin{table*}[!t]
  \centering
  \small
  \caption{Throughput of each leader-management action under each condition (single-condition runs, $n=7$), as a share of the best action's throughput. Triggers: progress timeout (PTO), periodic (PER), throughput (THR). Policies: round-robin (RR), election (EL), latency-aware (AW). \textbf{Bold}: within $5\%$ of the best action. $^\dagger$For the healthy WAN, where all actions achieve nearly the same throughput, the row gives the mean latency (ms) of clients at the near site, and bold marks the lowest latency.}
  \label{tab:conditions}
  \setlength{\tabcolsep}{4.5pt}
  \begin{tabular}{l p{4.4cm} rrrrrr r}
    \toprule
              &                      & \multicolumn{6}{c}{Share of the best throughput (\%)} & Best \\
    \cmidrule(lr){3-8}
    Condition & Fault                & \TORR & \PERRR & \PERE & \THRRR & \THRE & \TOAW & (tx/s) \\
    \midrule
    \multicolumn{9}{l}{\textit{LAN}} \\
    \cmidrule(r){1-9}
    Healthy & none
      & \opt{100} & \opt{100} & \opt{100} & \opt{100} & \opt{100} & -- & 8{,}132 \\
    Proposal delay & $r_1$, $r_2$ send one proposal per 100\,ms
      & \nopt{6} & \nopt{76} & \nopt{76} & \opt{100} & \opt{100} & -- & 7{,}750 \\
    Network delay & $+170$\,ms on every message
      & \nopt{21} & \opt{100} & \opt{98} & \nopt{21} & \nopt{11} & -- & 3{,}665 \\
    Delay and crashes & $+170$\,ms; $r_3$, $r_5$ crashed
      & \nopt{8} & \nopt{75} & \opt{100} & \nopt{6} & \nopt{5} & -- & 3{,}464 \\
    Targeted attack & DoS on $f$ replicas, following the leader
      & \nopt{9} & \nopt{9} & \nopt{40} & \nopt{75} & \opt{100} & -- & 5{,}478 \\
    \midrule
    \multicolumn{9}{l}{\textit{WAN: $r_1$, $r_2$ at the far site; 24\,ms one-way delay between sites}} \\
    \cmidrule(r){1-9}
    Healthy$^\dagger$ & none
      & \nopt{53.4} & \nopt{19.3} & \nopt{20.0} & \nopt{19.4} & \nopt{18.2} & \opt{5.8} & 8{,}133 \\
    Network delay & $+170$\,ms on every message
      & \nopt{15} & \opt{100} & \opt{98} & \nopt{14} & \nopt{14} & \nopt{14} & 3{,}556 \\
    Delay and crashes & $+170$\,ms; $r_3$, $r_5$ crashed
      & \nopt{7} & \nopt{76} & \opt{100} & \nopt{7} & \nopt{6} & \nopt{13} & 3{,}148 \\
    \bottomrule
  \end{tabular}
\end{table*}

Leader-based BFT protocols order transactions through a designated replica, the \emph{leader}. In PBFT~\cite{castro1999practical}, for example, replicas proceed through numbered \emph{views}, each with one leader. The leader proposes an order for client requests, and the other replicas vote on its proposals; a request commits once $2f{+}1$ of the $n = 3f{+}1$ replicas have voted for it. To replace the leader, replicas run a \emph{view change}: each replica sends a \vc message for the next view, carrying the requests it has voted for, and the leader of the next view collects a quorum of these messages and starts the view with a \nv message that carries those requests forward. Leader management makes the two decisions of \S\ref{sec:intro}: the \emph{trigger} decides \emph{when} to replace the leader, and the \emph{policy} decides \emph{which} replica leads next.

A trigger can be \emph{aggressive}, with a timeout close to the network delay, or \emph{conservative}, with a timeout well above it, and each fails under different conditions~\cite{spiegelman2021ace}. We consider three triggers:
\begin{itemize}[leftmargin=1em]
  \item \textbf{Progress timeout (PTO)} replaces the leader when no request executes within a deadline $d$, which grows with each view without progress. This aggressive trigger is used by PBFT~\cite{castro1999practical}.
  \item \textbf{Periodic (PER)} replaces the leader after a fixed tenure $T$, regardless of progress. This conservative trigger rotates the leader on a schedule, as in Spinning~\cite{veronese2009spin} and Streamlet~\cite{chan2020streamlet}.
  \item \textbf{Throughput (THR)} adds a performance check to PTO: it replaces the leader when its throughput falls below a fraction $b$ of the best recent throughput, as in Aardvark~\cite{clement2009making} and Prime~\cite{amir2011prime}.
\end{itemize}
Policies differ in whether they follow a public schedule, skip inactive replicas, or use measured performance. We consider three policies:
\begin{itemize}[leftmargin=1em]
  \item \textbf{Round-robin (RR)} assigns leaders in a fixed public order, as in PBFT~\cite{castro1999practical}.
  \item \textbf{Election (EL)} selects, among the replicas that announce their candidacy within a vote window, the one with the lowest verifiable random rank, so the next leader is unknown until it is elected, as in Algorand~\cite{gilad2017algorand}.
  \item \textbf{Latency-aware (AW)} selects the replica with the lowest predicted consensus latency, computed from measured network latencies, as in {\sc Aware}~\cite{berger2019resilient}.
\end{itemize}
Other policies, such as random selection from a public seed or reputation-based selection~\cite{cohen2022aware,zhang2021prosecutor}, fit the same policy interface (\S\ref{sec:policies}); we do not evaluate them here.

Our question is not how to design a new trigger or policy, but which existing ones a protocol should run. We therefore keep PBFT's replication protocol, which orders requests within a view, and replace only its leader management. We implement each trigger and policy on the same PBFT implementation, using only its rule for when to replace the leader or whom to select, and not the rest of the protocol it comes from, such as {\sc Aware}'s voting weights or Algorand's agreement protocol. Every difference in performance therefore comes from leader management alone. We run six actions, written trigger-policy: \TORR (PBFT's default), \PERRR, \PERE, \THRRR, \THRE and \TOAW.

We use $n = 7$ replicas ($f = 2$) and clients that offer 8,150 SmallBank transactions per second, just below saturation. We run each action under each condition for 30\,min (60\,min for EL actions, to average out their randomness) and report its mean throughput. In the local-area network (LAN), all replicas and clients run in one data center. In the wide-area network (WAN), five replicas run at a near site and two replicas, $r_1$ and $r_2$, at a far site, with a one-way delay of 24\,ms between the sites; clients at both sites split the load. The progress timeout is $d = 150$\,ms in the LAN and 200\,ms in the WAN, the tenure is $T = 10$\,s, and $b = 0.91$. Table~\ref{tab:conditions} gives the results.

\noindent\textbf{Healthy LAN.} With no faults, every action is within $0.3\%$ of the best, so leader management barely matters.

\noindent\textbf{Proposal delay.} Malicious replicas $r_1$ and $r_2$, whenever they lead, send one proposal every $100$\,ms, under the $150$\,ms timeout. This lowers throughput without stopping progress~\cite{amir2011prime,clement2009making}. Under \TORR, the timeout never fires and the initial malicious leader keeps leading, so \TORR keeps only $6\%$. The periodic trigger limits the damage, but the malicious replicas still lead about two of every seven tenures, so \PERRR and \PERE keep $76\%$. The throughput trigger replaces a malicious leader within about a second, so \THRRR and \THRE are best. Here the trigger decides performance.

\noindent\textbf{Network delay.} Every message is delayed by an extra $170$\,ms, modeling a network whose delay exceeds what the timeouts were calibrated for, for example under congestion or a routing change. Under the progress timeout, correct leaders are replaced before they can commit requests; the throughput trigger uses the same timeout and fails in the same way~\cite{spiegelman2021ace}. These actions keep only 11--21\% of the best throughput. The periodic trigger keeps each correct leader for its full tenure, which far exceeds the delay, so \PERRR and \PERE are best. The $170$\,ms is only one example: any fixed timeout fails under a large enough delay.

\noindent\textbf{Network delay with crashes.} In addition, replicas $r_3$ and $r_5$ have crashed. Round-robin keeps assigning leadership to them in their turns~\cite{cohen2022aware}, and under the delay only the periodic trigger makes progress, so each crashed leader costs a full tenure: \PERRR keeps 75\%. A crashed replica cannot announce its candidacy, so election never selects it, and \PERE is best. Here both decisions matter: the periodic trigger handles the delay, and election the crashes.

\noindent\textbf{Targeted attack.} An external adversary can concentrate its resources on the leader, which is easy to identify~\cite{giuliari2024empirical}. Our adversary launches a DoS attack on $f$ replicas at a time and needs $3$\,s to move an attack. An attacked leader proposes slowly enough to lower throughput, but not enough to trigger the progress timeout. \TORR therefore never replaces it and keeps $9\%$. Under round-robin, the adversary knows the next leader and attacks it in advance, so \PERRR also keeps $9\%$. Under election, a new leader usually runs unattacked until the adversary moves the attack, so \PERE keeps $40\%$. The throughput trigger replaces an attacked leader quickly, so \THRRR keeps $75\%$. \THRE combines both and is best. Here both decisions matter: the trigger must replace the attacked leader quickly, and the policy must keep its successor unpredictable.

\noindent\textbf{Wide-area deployment.} With no faults, all actions achieve nearly the same throughput, but the leader's location determines client latency~\cite{berger2019resilient}: a far leader adds a wide-area round trip to every commit. \TOAW keeps the leader at the near site, where clients observe a mean latency of $5.8$\,ms. The periodic and throughput triggers rotate leadership to the far replicas about two of every seven tenures, so near-site clients observe $18.2$--$20.0$\,ms. Under \TORR, the timeout never fires, so the initial leader, $r_1$, stays at the far site for the whole run, and near-site clients observe 53.4\,ms. Here both decisions matter: the trigger must not rotate the leader, and the policy must place it near the other replicas. Under network delay, with or without crashes, the WAN follows the LAN's pattern.

\noindent\textbf{Summary.} No action is best under every condition, and getting one decision right is not enough. Every trigger loses under some condition: the progress timeout under every fault, the periodic trigger under proposal delay and the targeted attack, and the throughput trigger under network delay. Every policy loses too: round-robin under crashes and the targeted attack, and election in the healthy WAN. Three conditions require the right trigger and the right policy together. Even \PERE, the action with the highest average share across the four LAN faults ($78.5\%$), keeps only $40\%$ under the targeted attack and raises near-site WAN latency from 5.8\,ms to 20.0\,ms. Since a deployment can face several of these conditions over time, any fixed action eventually performs poorly. This motivates choosing both the trigger and the policy at run time.

\section{Overview}
\label{sec:overview}

This section states \sys's assumptions and presents its architecture: the four layers that every replica runs, and how these layers interact to switch actions at run time.

\subsection{System Model}
\label{sec:model}

\sys inherits the system model of the protocol whose leader it manages. We consider BFT protocols with $n = 3f{+}1$ replicas, at most $f$ of which are Byzantine, and any number of Byzantine clients. A Byzantine replica may deviate arbitrarily from the protocol, for example by equivocating, omitting or delaying messages, or reporting false measurements, and Byzantine replicas may collude. An external adversary may also attack correct replicas, for example with a DoS attack, which slows them down but does not make them deviate from the protocol. The adversary is computationally bounded: it cannot forge the signatures of correct replicas, find hash collisions, or predict the output of a correct replica's verifiable random function (VRF)~\cite{vrf}.

Communication is point-to-point and authenticated, under partial synchrony~\cite{dwork1988consensus}: messages may be arbitrarily delayed before an unknown global stabilization time (GST) and are delivered within a bound $\Delta$ after it. Replicas do not need synchronized clocks; each uses its local clock only to measure timeouts. Safety holds at all times, and liveness only after GST. \sys adds one assumption: communication between a replica and its learning agent, which runs on the same host, is reliable and timely.

\subsection{System Architecture}
\label{sec:arch}

\begin{figure}[t]
\centering
\begin{tikzpicture}[x=1cm, y=1cm, >={Stealth[length=1.4mm]},
  box/.style={draw=black!70, line width=0.5pt},
  arr/.style={draw=black!80, line width=0.6pt},
  name/.style={inner sep=0pt, font=\scriptsize\bfseries, anchor=west},
  desc/.style={inner sep=0pt, font=\scriptsize, anchor=west},
  num/.style={inner sep=0.5pt, font=\scriptsize, fill=white}]
  \draw[box, fill=green!10]  (0.5,2.25) rectangle (7.7,2.80);
  \node[name] at (0.6,2.525) {Learning agent};
  \node[desc] at (2.85,2.525) {\cstep{3} retrain on $(s_{g-1}, a_g, r_g)$, \cstep{4} infer $a_{g+1}$};
  \draw[box, fill=orange!14] (0.5,1.50) rectangle (7.7,2.05);
  \node[name] at (0.6,1.775) {Coordination};
  \node[desc] at (2.85,1.775) {\cstep{2} agree on $\mathcal{R}_g$ $\rightarrow$ state $s_g$, reward $r_g$};
  \draw[box, fill=violet!16, line width=1.1pt] (0.5,0.75) rectangle (7.7,1.30);
  \node[name] at (0.6,1.025) {Leader mgmt.};
  \node[desc] at (2.85,1.025) {$a_g$ = (trigger: when, policy: who)};
  \draw[box, fill=blue!9]    (0.5,0.00) rectangle (7.7,0.55);
  \node[name] at (0.6,0.275) {Replication};
  \node[desc] at (2.85,0.275) {orders requests in views $(g,c)$};
  \draw[arr, ->] (0.5,0.275) -- (0.2,0.275) -- (0.2,1.775) -- (0.5,1.775);
  \node[num] at (0.2,1.025) {\cstep{1}};
  \draw[arr, ->] (7.5,2.05) -- (7.5,2.25);
  \draw[arr, ->] (7.7,2.525) -- (8.0,2.525) -- (8.0,1.025) -- (7.7,1.025);
  \node[num] at (8.0,1.775) {\cstep{5}};
  \draw[arr, ->] (7.5,0.75) -- (7.5,0.55);
  \node[inner sep=0pt, font=\scriptsize, anchor=east] at (7.4,0.65) {\cstep{6}};
\end{tikzpicture}
\caption{The four layers every replica runs.}
\label{fig:stack}
\end{figure}
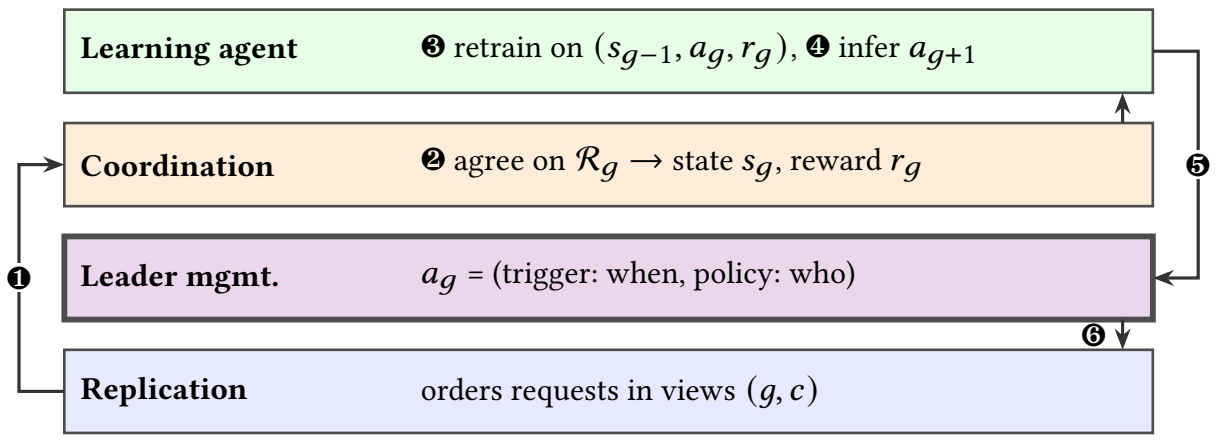

Replicas run in \emph{generations}. Throughout generation $g$, every replica runs the same action $a_g$, and views are numbered $(g, c)$, where $c$ is the view within $g$. Every replica runs the four layers of Figure~\ref{fig:stack}; there is no central learner or coordinator.

\noindent\textbf{Replication.} The bottom layer is a leader-based replication protocol that orders and executes client requests. Any leader-based protocol that provides the interface of \S\ref{sec:protocol-req} can be used, and the layers above run unchanged. Our prototype supports two: PBFT, in which replicas broadcast their votes to all replicas (quadratic communication), and a linear variant, in which the leader collects the votes and forwards them as a certificate, as in SBFT~\cite{gueta2019sbft}.

\noindent\textbf{Leader management.} This layer holds the current action $a_g$. Its trigger decides \emph{when} the replicas replace the leader, and its policy decides \emph{which} replica succeeds it. The layer monitors replication progress, starts view changes, and accepts a \nv only from the leader its policy selects.

\noindent\textbf{Coordination.} This layer runs its own agreement, over its own messages and outside the replication path. Once per generation, the replicas use it to agree on a set of reports $\mathcal{R}_g$. Any validated Byzantine agreement protocol can serve; we use a one-shot PBFT instance (\S\ref{sec:coord-protocol}). Each replica then takes the median of each field of $\mathcal{R}_g$, which gives the state $s_g$ and the reward $r_g$.

\noindent\textbf{Learning agent.} The top layer runs beside each replica. It receives $s_g$, $r_g$ and the action that ran, $a_g$, retrains on the new reward, and infers the next action $a_{g+1}$. Correct agents are deterministic, share a random seed and receive the same inputs in every generation, so every correct replica infers the same action without voting on it. The agent is replaceable: \S\ref{sec:eval-learners} compares twelve learning algorithms behind the same interface.

\begin{figure*}[t]
\centering
\begin{tikzpicture}[x=1cm, y=1cm, >={Stealth[length=1.6mm]},
  box/.style={draw=black!70, line width=0.5pt},
  arr/.style={draw=black!80, line width=0.6pt},
  txt/.style={inner sep=0pt, outer sep=0pt}]
  \draw[box, fill=green!10] (9.3,2.4) rectangle (12.9,2.9);
  \node[txt, font=\scriptsize] at (11.1,2.65) {\cstep{3} retrain, \cstep{4} infer $a_{g+1}$};
  \draw[box, fill=orange!14] (6.6,1.6) rectangle (9.3,2.1);
  \node[txt, font=\scriptsize] at (7.95,1.85) {\cstep{2} agree on $\mathcal{R}_g$};
  \draw[box, fill=violet!9] (12.9,0.8) rectangle (14.5,1.3);
  \node[txt, font=\scriptsize] at (13.7,1.05) {\cstep{5} set $a_{g+1}$};
  \draw[box, fill=blue!9] (2.5,0.0) rectangle (3.6,0.5);
  \node[txt, font=\scriptsize] at (3.05,0.25) {$(g,0)$};
  \draw[box, fill=blue!9] (3.6,0.0) rectangle (4.7,0.5);
  \node[txt, font=\scriptsize] at (4.15,0.25) {$(g,1)$};
  \draw[box, fill=blue!9] (4.7,0.0) rectangle (5.2,0.5);
  \node[txt, font=\scriptsize] at (4.95,0.25) {$\ldots$};
  \draw[box, fill=blue!9] (5.2,0.0) rectangle (12.9,0.5);
  \node[txt, font=\scriptsize] at (9.05,0.25) {$(g,c), \ldots$: still runs $a_g$};
  \draw[box, fill=white, dashed] (12.9,0.0) rectangle (15.1,0.5);
  \node[txt, font=\scriptsize] at (14.0,0.25) {\cstep{6} view change};
  \draw[box, fill=blue!22] (15.1,0.0) rectangle (17.4,0.5);
  \node[txt, font=\scriptsize] at (16.25,0.25) {runs $a_{g+1}$};
  \draw[arr, ->] (6.6,0.5) -- (6.6,1.6);
  \draw[arr, ->] (9.3,2.1) -- (9.3,2.4);
  \draw[arr, ->] (12.9,2.4) -- (12.9,1.3);
  \draw[arr, ->] (12.9,0.8) -- (12.9,0.5);
  \draw[arr, ->] (2.5,-0.3) -- (17.5,-0.3);
  \draw[arr, -] (2.5,-0.2) -- (2.5,-0.4);
  \draw[arr, -] (6.6,-0.2) -- (6.6,-0.4);
  \draw[arr, -] (15.1,-0.2) -- (15.1,-0.4);
  \node[txt, font=\scriptsize, anchor=east] at (2.35,2.775) {\textbf{Learning}};
  \node[txt, font=\scriptsize, anchor=east] at (2.35,2.525) {\textbf{agent}};
  \node[txt, font=\scriptsize, anchor=east] at (2.35,1.975) {\textbf{Coordination}};
  \node[txt, font=\scriptsize, anchor=east] at (2.35,1.175) {\textbf{Leader}};
  \node[txt, font=\scriptsize, anchor=east] at (2.35,0.925) {\textbf{management}};
  \node[txt, font=\scriptsize, anchor=east] at (2.35,0.25) {\textbf{Replication}};
  \node[txt, font=\scriptsize, anchor=east] at (6.45,1.97) {\cstep{1} generation timer fires:};
  \node[txt, font=\scriptsize, anchor=east] at (6.45,1.73) {report of $g$};
  \node[txt, font=\scriptsize, anchor=west] at (9.45,2.25) {$s_g$, $r_g$};
  \node[txt, font=\scriptsize, anchor=west] at (13.05,1.85) {$a_{g+1}$};
  \node[txt, font=\scriptsize] at (2.5,-0.55) {enter $g$ with $a_g$};
  \node[txt, font=\scriptsize] at (6.6,-0.55) {generation timer};
  \node[txt, font=\scriptsize] at (15.1,-0.55) {$(g{+}1, 0)$};
  \node[txt, font=\scriptsize] at (17.3,-0.55) {time};
\end{tikzpicture}
\caption{One generation at replica $i$, in the layers of Figure~\ref{fig:stack} (time not to scale).}
\label{fig:switch-timeline}
\end{figure*}
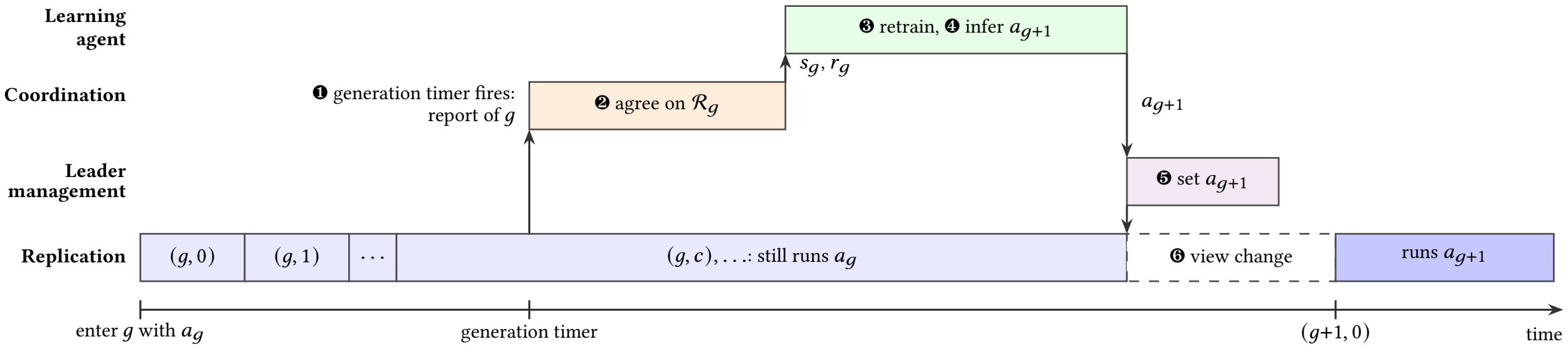

A change of action affects only the leader-management layer. Figure~\ref{fig:switch-timeline} follows one generation at one replica. When the replica enters generation $g$ with action $a_g$, it starts its \emph{generation timer}. Within $g$, only the trigger moves the replica from view $(g, c)$ to $(g, c{+}1)$. When the generation timer fires, the generation ends in six steps.
\cstep{1}~The replica signs and broadcasts its report of $g$: the state and the reward it measured since entering $g$.
\cstep{2}~The coordination layer agrees on the report set $\mathcal{R}_g$, while the replication layer continues to order requests under $a_g$.
\cstep{3}~The agent retrains. Since the reward $r_g$ measures $a_g$, which the agent chose from $s_{g-1}$, it retrains on $(s_{g-1}, a_g, r_g)$.
\cstep{4}~The agent infers $a_{g+1}$ from $s_g$.
\cstep{5}~The replica enters $g{+}1$: it installs the trigger and the policy of $a_{g+1}$, restarts the generation timer, and starts measuring for its next report.
\cstep{6}~The replica sends a \vc for view $(g{+}1, 0)$, whose leader the policy of $a_{g+1}$ selects.
The switch is thus an ordinary view change: requests already voted on carry over to the new view.

\section{The Leader-Management Layer}
\label{sec:layer}

This section details the leader-management layer: how views are numbered, the trigger and policy interfaces with three instances of each, and what the layer requires from the replication protocol.

\subsection{Views}
\label{sec:views}

Leader-based protocols number views consecutively. We extend the view number to a pair $(g, c)$, ordered lexicographically: $g$ is the generation, throughout which every replica runs the same action $a_g$, and $c$ is the view within it. Within $g$, a replica moves to $(g, c{+}1)$ when its trigger fires. As in PBFT, a replica that receives \vc messages from $f{+}1$ other replicas for later views of $g$ moves to the smallest of these views, so that no correct replica stays behind. A replica leaves $g$ when its agent infers the next action $a_{g+1}$: it then starts a view change to $(g{+}1, 0)$, whose leader the policy of $a_{g+1}$ selects.

Algorithm~\ref{alg:move} shows how replica $i$ moves between views, and Algorithm~\ref{alg:select} how it selects and installs the next leader. Both use the same state: $\mathit{view}$ is the view $i$ has installed by accepting its \nv, $\mathit{next}$ is the view $i$ is moving to, $\mathit{leader}$ is the leader of $\mathit{view}$, and $a = (\mathit{trigger}, \mathit{policy})$ is the current action.

\begin{algorithm}[t]
\caption{Moving between views, at replica $i$}
\label{alg:move}
\begin{algorithmic}[1]
\Statex \textbf{State:} $\mathit{view}$, $\mathit{next}$, $\mathit{leader}$, $a = (\mathit{trigger}, \mathit{policy})$
\Upon{$\mathit{trigger}.\texttt{leave}$ in view $(g, c)$} \Comment{the trigger fires}
  \State \Call{EnterViewChange}{$(g, c{+}1)$} \label{ln:leave}
\EndUpon
\Statex \Comment{a generation switch calls \textsc{EnterViewChange}$((g{+}1, 0))$
  (Algorithm~\ref{alg:generation}, line~\ref{ln:g-switch})}
\Procedure{EnterViewChange}{$v$} \label{ln:evc}
  \State $\mathit{next} \gets v$; stop ordering requests in $\mathit{view}$
  \State \textbf{if} $\mathit{policy} = \mathrm{EL}$ \textbf{then} multicast $\langle \text{Rank}, v, \pi \rangle_{\sigma_i}$
    \Comment{$\pi$: VRF proof (\S\ref{sec:policies})}
  \State multicast $\langle \textsf{view-change}, v, \ldots \rangle_{\sigma_i}$ \Comment{as in PBFT} \label{ln:vc}
\EndProcedure
\end{algorithmic}
\end{algorithm}

\subsection{Triggers}
\label{sec:triggers}

A trigger decides when a replica leaves its installed view, based on what the replica observes in it. When the trigger raises \texttt{leave}, the replica starts a view change (Algorithm~\ref{alg:move}, line~\ref{ln:leave}).

\smallskip
\noindent\fbox{\parbox{\dimexpr\columnwidth-2\fboxsep-2\fboxrule\relax}{%
\small
\textbf{Trigger interface}\\
\texttt{install}$(v)$: called when the replica installs view $v$.\\
\texttt{progress}$()$: called by the replication layer as requests execute in $v$.\\
raises \texttt{leave}: the replica should leave $v$.}}
\smallskip

\noindent\textbf{Progress timeout (PTO)} raises \texttt{leave} when no request executes for a deadline $d$, restarted whenever a request executes. The deadline grows with each consecutive view in which no request executes, and returns to $d$ once one does. \textbf{Periodic (PER)} raises \texttt{leave} once the view has lasted a tenure $T$ since it was installed, regardless of progress. \textbf{Throughput (THR)} keeps PTO's deadline and monitors the leader's performance~\cite{clement2009making}: at a fixed interval, it raises \texttt{leave} if the throughput of the current view is below a bar. The bar starts at a fraction $b$ of the best throughput among the last $n$ views and rises by a fixed fraction at each check the leader passes, so every leader eventually falls below it; THR thus also rotates leaders.

A trigger also bounds how long a replica waits for the \nv of the next view once it holds $2f{+}1$ \vc messages for it (Algorithm~\ref{alg:select}, line~\ref{ln:nv-wait}): PTO and THR wait for their deadline, and PER for $T$. If the wait expires, the replica moves to the following view. We calibrate $d$ once per deployment from the measured duration of a view change, i.e., the time until requests execute again.

\subsection{Policies}
\label{sec:policies}

A policy decides who leads the next view and gives every replica a way to verify that decision. Since correct replicas run the same action $a_g$, its \texttt{select} and \texttt{verify} functions let them agree on the leader of every view $(g, c)$ (Algorithm~\ref{alg:select}).

\smallskip
\noindent\fbox{\parbox{\dimexpr\columnwidth-2\fboxsep-2\fboxrule\relax}{%
\small
\textbf{Policy interface}\\
\texttt{select}$(v)$: called with $2f{+}1$ valid \vc messages for $v$; selects the leader of $v$, which builds the \nv, and a certificate.\\
\texttt{verify}$(v, L, \mathit{cert})$: called on every \nv for $v$ from sender $L$; the replica installs $v$ only if it returns true.}}
\smallskip

\noindent\textbf{Round-robin (RR)} selects replica $c \bmod n$ as the leader of view $(g, c)$, so leaders follow a fixed public order. It needs no certificate: \texttt{verify} only checks that the \nv comes from that replica.

\begin{algorithm}[t]

\caption{Selecting and installing the leader, at replica $i$}
\label{alg:select}
\begin{algorithmic}[1]
\Upon{receiving valid $\langle \textsf{view-change}, \mathit{next}, \ldots \rangle$ from $2f{+}1$ distinct replicas}
  \State $\mathit{policy}.\texttt{select}(\mathit{next})$ \Comment{RR, AW: local; EL: subprotocol} \label{ln:select}
  \State start the new-view wait \Comment{bounded by the trigger}
  \label{ln:nv-wait}
\EndUpon
\Upon{$\mathit{policy}$ selecting $i$ to lead $\mathit{next}$, with $\mathit{cert}$}
    \Comment{$\mathit{cert} = \bot$ under RR and AW}
  \State multicast $\langle \textsf{new-view}, \mathit{next}, \ldots, \mathit{cert} \rangle_{\sigma_i}$
    \Comment{rest as in PBFT} \label{ln:nv-send}
\EndUpon
\Upon{the \textsf{new-view} wait expiring}
  \State \Call{EnterViewChange}{$(\mathit{next}.g, \mathit{next}.c{+}1)$}
\EndUpon
\Upon{receiving $\langle \textsf{new-view}, v, \ldots, \mathit{cert} \rangle_{\sigma_L}$}
  \State \textbf{if} $v \le \mathit{view}$ or $v < \mathit{next}$ \textbf{then return}
  \State \textbf{if} $v.g > \mathit{next}.g$ \textbf{then} hold it until $i$ moves to $v.g$,
    then re-check; \textbf{return}
  \State \textbf{if} $\neg\,\mathit{policy}.\texttt{verify}(v, L, \mathit{cert})$ or the \textsf{new-view} is
    invalid as in PBFT \textbf{then return} \label{ln:verify}
  \State $\mathit{view} \gets v$; $\mathit{next} \gets v$; $\mathit{leader} \gets L$
  \State $\mathit{trigger}.\texttt{install}(v)$
\EndUpon
\end{algorithmic}
\end{algorithm}

\noindent\textbf{Election (EL)} adapts Algorand's proposer selection~\cite{gilad2017algorand}; its \texttt{select} is a short subprotocol rather than a local computation. Every replica that enters the view change multicasts its \emph{rank} for the view: the output of its VRF~\cite{vrf} on a seed known to all replicas for that view, with a proof that anyone can check against the replica's public key. No replica can choose its rank, and no one can predict a correct replica's rank before it is sent. Once a replica holds $2f{+}1$ \vc messages, it waits up to a vote window for the others' ranks, then sends $\langle \text{Vote}, v, j \rangle_{\sigma_i}$ to the replica with the lowest rank it holds. A replica that collects $2f{+}1$ Votes becomes the leader, and its \nv carries these votes as the certificate that \texttt{verify} checks. If no replica collects $2f{+}1$ Votes, the \nv wait expires and the replicas move to the next view. After GST, a vote window of $2\Delta$ suffices: once some replica holds $2f{+}1$ \vc messages, every correct replica joins the view change within $\Delta$ (since $f{+}1$ \vc messages for a later view pull a replica into it), and its rank arrives within another $\Delta$. If the lowest rank then belongs to a correct replica, all correct replicas vote for it; this happens in each view with probability at least $(2f{+}1)/n$.

\noindent\textbf{Latency-aware (AW)} follows {\sc Aware}'s leader relocation~\cite{berger2019resilient}. Each replica measures its round-trip times to the other replicas and includes them, as a \emph{latency vector}, in its report (\S\ref{sec:coord-protocol}). The agreed report set of the previous generation thus gives every replica the same \emph{latency matrix}. For each link, the matrix takes the larger of the two measurements, so no replica can make itself look closer than it is. From the matrix, every replica predicts the consensus latency of each replica as leader by simulating PBFT's quorums, as {\sc Aware} does, and orders the replicas by it. \texttt{select} chooses the $(c \bmod n)$-th replica in this order as the leader of view $(g, c)$, so each generation starts with the replica predicted to be fastest; \texttt{verify} checks the sender of the \nv against this order.

A policy may use its own messages (EL) or the agreed report set (AW), but never anything that only one replica observes, so all correct replicas arrive at the same leader.

\subsection{Requirements on the Replication Layer}
\label{sec:protocol-req}

The leader-management layer interacts with the replication protocol only through four mechanisms: (i) views that can be numbered as $(g, c)$; (ii) a \vc that the layer can start (Algorithm~\ref{alg:move}, line~\ref{ln:vc}) and that carries the requests already voted on into the next view; (iii) a \nv whose sender every replica can check and which can carry the policy's certificate (Algorithm~\ref{alg:select}, lines~\ref{ln:nv-send} and~\ref{ln:verify}); and (iv) events for executed requests, which the trigger uses to monitor progress. Any leader-based protocol that provides these four mechanisms can run the layer unchanged. PBFT provides all four, and so does our linear variant, which follows SBFT's communication pattern~\cite{gueta2019sbft} without its threshold signatures; the two differ only in how votes travel within a view.

\section{Coordination and Switching}
\label{sec:coord}

Once per generation, the replicas agree on what the generation measured, derive the same next action from it, and switch to it together. We present the protocol and then the guarantees of the coordination and replication layers.

\begin{algorithm}[t]

\caption{One generation $g$, at replica $i$}
\label{alg:generation}
\begin{algorithmic}[1]
\Statex \textbf{State:} $g$, $a$, $\mathcal{R}_g$, $Q_g$; $\mathit{reportSet}_i$, the valid \reps
  $i$ holds for $g$
\Upon{the generation timer firing, or $|\mathit{reportSet}_i|$ reaching $f{+}1$} \label{ln:g-report}
  \State $(s^i_g, r^i_g) \gets$ the state and reward $i$ measured over its window in $g$
     \label{ln:g-measure} 
  \State multicast $\langle \textsf{report}, g, s^i_g, r^i_g \rangle_{\sigma_i}$, once per generation
    \Comment{with $i$'s latency vector if an AW action can run}
\EndUpon
\Upon{receiving a valid $\langle \textsf{report}, g, \ldots \rangle_{\sigma_j}$}
  \State add it to $\mathit{reportSet}_i$ \Comment{one per sender} \label{ln:g-collect}
\EndUpon
\Upon{$|\mathit{reportSet}_i|$ reaching $2f{+}1$}
  \State $\mathit{VBA}_g.\Call{Propose}{\mathit{reportSet}_i}$
  \Comment{at coordination leader}
  \label{ln:g-propose}
\EndUpon
\Upon{$\mathit{VBA}_g$ deciding $\mathcal{R}_g$ with certificate $Q_g$} \label{ln:g-decide}
  \State multicast $\langle \text{C-Cert}, g, \mathcal{R}_g, Q_g \rangle_{\sigma_i}$
     \label{ln:g-certsend}
  \State $(s_g, r_g) \gets$ the median of each field of the $s^j_g$ and $r^j_g$ in
    $\mathcal{R}_g$ \label{ln:g-median}
  \State give $(s_g, r_g)$ to the agent\label{ln:g-agent} 
\EndUpon
\Upon{the agent inferring $a_{g+1}$} \label{ln:g-next}
  \State $a \gets a_{g+1}$; open the report window for $g{+}1$; arm the generation timer
    \label{ln:g-timer}
  \State \textbf{if} an AW action can run \textbf{then} build $g{+}1$'s latency matrix from
    $\mathcal{R}_g$ \Comment{\S\ref{sec:policies}} \label{ln:g-matrix}
  \State \Call{EnterViewChange}{$(g{+}1, 0)$} \Comment{Algorithm~\ref{alg:move}, line~\ref{ln:evc}} \label{ln:g-switch}
\EndUpon
\end{algorithmic}
\end{algorithm}

\subsection{Coordination Protocol}
\label{sec:coord-protocol}

Each generation ends by a timer rather than after a number of committed requests, because while learning, the agent will sometimes choose an action that stalls replication; \TORR{}, for instance, replaces every correct leader before it makes progress under a large network delay. Replica $i$ starts its timer when it enters generation $g$. When the timer expires, or when $i$ receives \reps for $g$ from $f{+}1$ distinct replicas, whichever comes first, $i$ multicasts its own signed \rep (Algorithm~\ref{alg:generation}, line~\ref{ln:g-report}). The \rep contains the state $s^i_g$ and the reward $r^i_g$ that $i$ measured since entering $g$ (line~\ref{ln:g-measure}), and its latency vector when an AW action can run (\S\ref{sec:policies}). The $f{+}1$ threshold lets a replica that entered $g$ late send its \rep on time, while ensuring that faulty replicas alone cannot trigger a correct \rep. The timer's length grows with $n$, so that under a trigger with a bounded tenure, about $n$ leaders take a turn in each generation and the reward reflects the action rather than a few of its leaders.

The coordination layer runs one validated Byzantine agreement (VBA)~\cite{cachin2001secure} instance per generation, independently of the replication layer. A replica keeps the valid \reps it receives for $g$ in $\mathit{reportSet}_i$, one per sender (line~\ref{ln:g-collect}). Once the instance's leader, the \emph{coordination leader}, holds \reps from $2f{+}1$ distinct replicas, it proposes that set (line~\ref{ln:g-propose}). A set is valid if it contains at least $2f{+}1$ \reps for $g$, each correctly signed by a distinct replica. VBA ensures that all correct replicas that decide obtain the same valid set $\mathcal{R}_g$, and, after GST, that every correct replica eventually decides. Our prototype instantiates VBA as one-shot PBFT~\cite{castro1999practical}. A replica that decides multicasts $\mathcal{R}_g$ with its commit certificate $Q_g$ in a \textsf{C-Cert} message (line~\ref{ln:g-certsend}), so that a replica that a faulty coordination leader kept in the dark still learns the decision (line~\ref{ln:g-decide}).

A replica that decides takes the median of each field of the state and the reward over the \reps in $\mathcal{R}_g$, which gives $s_g$ and $r_g$ (line~\ref{ln:g-median}). The median is robust to false \reps: since at most $f$ of the at least $2f{+}1$ \reps are faulty, each median lies between two correct values, so faulty replicas cannot move it outside the range that correct replicas measured~\cite{wu2025bftbrain}. The replica then gives $(s_g, r_g)$ to its agent, which retrains and infers $a_{g+1}$. Each agent is a deterministic function of the committed sets and the shared seed, $a_{g+1} = A(\mathcal{R}_1, \ldots, \mathcal{R}_g; \mathit{seed})$, so correct replicas derive the same action without voting on it.

When its agent returns $a_{g+1}$, the replica enters $g{+}1$: it sets $a_{g+1}$, opens its report window, arms its generation timer, builds the latency matrix from $\mathcal{R}_g$ if an AW action can run, and starts the view change to $(g{+}1, 0)$ (lines~\ref{ln:g-next}--\ref{ln:g-switch}). The switch runs even if $a_{g+1} = a_g$, so every generation starts in view $(g{+}1, 0)$.

\subsection{Correctness Arguments}
\label{sec:guarantees}

We state the safety and liveness guarantees of the coordination and replication layers, with proof sketches.

\begin{lemma}[Coordination safety]
\label{lem:coor-safety}
Correct replicas decide the same valid $\mathcal{R}_g$ and enter $g{+}1$ with the same action.
\end{lemma}

\begin{proof}[Proof sketch]
VBA's agreement and external validity give the first part. A replica enters $g{+}1$ only after it decides $\mathcal{R}_g$ (Algorithm~\ref{alg:generation}, line~\ref{ln:g-next}), so replicas process generations in order, and all start from the same action and agent state. By induction on $g$, their agents have received the same sequence of states and rewards through $g$. Since an agent is deterministic given these inputs and the shared seed, they select the same $a_{g+1}$.
\end{proof}

\begin{lemma}[Coordination liveness]
\label{lem:coor-liveness}
In every generation $g$, every correct replica eventually decides $\mathcal{R}_g$, invokes its agent on $\mathcal{R}_g$, and enters $g{+}1$.
\end{lemma}

\begin{proof}[Proof sketch]
Every correct replica sends its \rep for $g$ by the time its generation timer expires (Algorithm~\ref{alg:generation}, line~\ref{ln:g-report}). Since at least $2f{+}1$ replicas are correct, after GST every correct coordination leader eventually holds enough valid \reps for $g$ to propose a set, even if replication stalls. By VBA termination, every correct replica eventually decides $\mathcal{R}_g$ (line~\ref{ln:g-decide}). Each then invokes its agent on the measurements derived from $\mathcal{R}_g$ and enters $g{+}1$ when the agent returns $a_{g+1}$ (lines~\ref{ln:g-agent}--\ref{ln:g-switch}).
\end{proof}

\begin{lemma}[Replication safety]
\label{lem:rep-safety}
Under every action and across every switch, no two correct replicas commit different requests at the
same sequence number.
\end{lemma}

\begin{proof}[Proof sketch]
Within a view, replicas follow the replication protocol's usual voting and commit rules. During a view change, a correct replica accepts a \nv only if it carries forward the requests required by the view-change evidence. This check prevents a later view from committing a different request at a sequence number where a correct replica has already committed one. A generation switch is an ordinary view change to $(g{+}1,0)$, so the same guarantee holds across switches.
\end{proof}

\begin{lemma}[Replication liveness]
\label{lem:rep-liveness}
After GST, under every action, requests continue to commit with probability~1.
\end{lemma}

\begin{proof}[Proof sketch]
We assume that, after GST, trigger deadlines are long enough, or grow long enough within a generation, for $2f{+}1$ correct replicas to install a view with a correct leader and commit a request, and that a generation allows time for up to $f{+}1$ successive view attempts before the next switch. By coordination safety, correct replicas enter each generation with the same action, so under RR and AW they compute the same leader for each view: RR's order is public, and AW's is computed from the agreed report set (Algorithm~\ref{alg:generation}, line~\ref{ln:g-matrix}). Both orders are permutations of all $n$ replicas, so in every generation, any $f{+}1$ consecutive views include a correct leader. If a view stalls, its deadline moves replicas to the next view. Under EL, once the vote window covers message delivery, every correct replica receives every correct rank, so whenever the lowest rank belongs to a correct replica, all correct replicas vote for it. Since ranks are fresh for each view, this occurs with probability at least $(2f{+}1)/n$ per attempt, so repeated attempts succeed with probability~1. In either case, once $2f{+}1$ correct replicas share a view with a correct leader, the timing assumption gives them enough time to commit before the next view change.
\end{proof}

\section{Learning Agent}
\label{sec:learning}

This section presents the learning agent that runs beside each replica. We formalize the learning problem, define the state, reward and actions, and then present the predictive model and how it combines the throughput and latency objectives.

\subsection{Problem Formulation}
\label{sec:formulation}

We formulate the choice of action as a contextual multi-armed bandit (CMAB) problem, with one decision per generation. When generation $g$ ends, the agent observes the state $s_g$ measured in $g$, selects the next action $a_{g+1}$ from the leader-management actions (the arms), and receives the reward $r_{g+1}$ when $g{+}1$ ends. Its goal is to maximize the cumulative reward. CMABs assume that decisions are independent: an action does not affect the states that later decisions see, and the best action depends only on the state. Our conditions largely fit this assumption, since no trigger or policy makes a network delay disappear or a slow leader fast. The state, however, is measured under the previous action; \S\ref{sec:predictive} explains how the agent accounts for this dependency.

We use Thompson sampling~\cite{tstutorial} to balance exploration and exploitation. The agent holds a prior over the reward function $h$, which gives each action's reward in a context, and updates it with observed data $D$. Rather than acting on the single model that best fits $D$, Thompson sampling draws a model $\tilde{h}$ from the posterior $P(h \mid D)$ at each decision and selects the action with the highest reward under $\tilde{h}$. Where the data pin down an action's reward, the draws stay close to the posterior mean; where data are thin, the draws spread, and an action is tried in proportion to its probability of being best. Exploration thus fades as data accumulate, with no rate to tune, unlike in $\varepsilon$-greedy, which explores at a fixed rate, or in upper confidence bound (UCB) methods, whose exploration weight is usually tuned by hand~\cite{linucb,gpucb}.

\subsection{State, Reward and Actions}
\label{sec:state-reward}

Each replica measures the state and the reward over its \emph{window} in $g$, from entering $g$ to sending its report. Since an action makes only two decisions, leader management can underperform in only two ways: it can replace leaders that should stay, or keep leaders that should go. Every condition we consider, whether a crashed replica, network congestion or a targeted attack, makes some actions underperform in one or both of these ways. The state therefore has one feature for each. It does not depend on the action space, so a new action can be added without changing the state.

\noindent\textbf{View-change rate.} No request commits during a view change, so how often leaders are replaced bears directly on throughput. Some replacements are the action's own, such as rotation after a fixed tenure; others are caused by the condition, such as a network delay that makes deadlines expire before correct leaders make progress. Each replica counts the view changes it enters and divides the count by the length of its window.

\noindent\textbf{Proposal interval.} Every request is ordered through a leader's proposal, so the system runs only as fast as its leader proposes. An attacked leader proposes slowly, and only an action that monitors performance replaces it early; a crashed leader proposes nothing until it is replaced. Each replica measures the average time between consecutive proposals it receives over its window.

\noindent\textbf{Reward.} The reward $r_g = (\tau_g, \ell_g)$ consists of the throughput and the consensus latency, which the agent combines as \S\ref{sec:objectives} describes. The throughput is the number of client requests executed per second over the window. The latency is sampled on a fixed fraction of the proposals. For a sampled proposal, the leader attaches the $2f{+}1$ signed commit votes it collected to its next proposal, as a certificate that the sampled proposal committed. Each replica measures the time from receiving the sampled proposal to receiving this certificate. Both messages travel from the leader over the same path, so each correct replica measures the leader's time to commit, regardless of its own distance from the leader. Each replica reports the mean of its samples.

Every feature comes from the protocol's normal execution, with no extra messages, which keeps measurement lightweight. Every feature is also measured in the same way by all correct replicas, which execute the same requests, see the same proposals and enter the same view changes. This matters for aggregation: the median of any $2f{+}1$ reports lies between two correct values, so a malicious coordination leader, which chooses which reports to include, and malicious replicas, which report arbitrary values, can move it only within the range of the correct values. A feature on which correct replicas legitimately differ leaves a wide range. If replicas instead timed their own probe requests, far-site replicas in the WAN would measure a high latency regardless of the leader, and a faulty coordination leader could combine their values with false reports to make an action with near leaders look like one with far leaders.

\noindent\textbf{Actions.} The action space consists of the actions of \S\ref{sec:motivation}: \TORR, \PERRR, \PERE, \THRRR{} and \THRE{} on the LAN, plus \TOAW{} on the WAN (\S\ref{sec:objectives}). Actions need no features of their own, since the agent keeps a separate model per action.

\subsection{Predictive Model}
\label{sec:predictive}

Given the context, the agent predicts the reward of each action and selects an action by Thompson sampling on these predictions. The state, however, has a \emph{one-step dependency}: $s_g$ is measured under $a_g$ and reflects that action as well as the condition; for example, its view changes can come from either. Unlike in a general Markov decision process, the dependency is limited to a single step: each replica measures the state afresh in every generation, so given $a_g$, the prediction of the next best action does not depend on earlier actions. We therefore include the previous action in the context: the context of decision $a_{g+1}$ is $x_g = (s_g, a_g)$, and each generation adds the record $(x_{g-1}, r_g)$ to the records of the action that ran, $a_g$. The decisions are still not fully independent, since the action chosen for $g{+}1$ shapes the next context. Regret bounds for bandit algorithms assume contexts that do not depend on the learner's actions, so we claim no regret bound.
We model each action's reward with a Gaussian process (GP)~\cite{gpml}: for each action $a$, the reward of $a$ in context $x$ is a function $h_a(x)$ with a GP prior. The input encodes the context as the logarithms of the two features, which span orders of magnitude, and a one-hot encoding of the previous action. The kernel is squared-exponential, with one length scale per input, and rewards carry Gaussian observation noise. The prior's mean and variance are those of all rewards recorded so far. Given the records of $a$, the posterior of $h_a(x_g)$ is Gaussian, with mean $\mu_a(x_g)$ and variance $\sigma_a^2(x_g)$ in closed form. With several objectives, the agent keeps one GP per action and objective, over the same inputs.

Since this posterior is exact, Thompson sampling draws from it directly; this is GP-TS~\cite{kernelts}. At each decision, the agent draws $\tilde{h}_a \sim \mathcal{N}(\mu_a(x_g), \sigma_a^2(x_g))$ for every action $a$ and selects the action with the highest draw. An action with no records draws from the prior, whose spread gives it a chance to be tried. All agents draw with the same seed, so correct agents given the same report sets select the same action. The posterior variance $\sigma_a^2(x)$ balances exploration and exploitation. It is small near the contexts in which $a$ was tried, so there the draws stay close to the means and the best action wins; away from them it returns to the prior's, so the draws widen. When a new condition begins, its state lies away from the data, every action's draw is wide, and the agent explores again. \S\ref{sec:eval-learners} compares this behavior with other models and exploration strategies.

For a GP, retraining amounts to conditioning the posterior on the new record, and inference to drawing from each action's posterior at $x_g$. Conditioning is cubic in an action's number of records~\cite{gpml}; a window over recent records bounds this cost.

\subsection{Objectives: Throughput and Latency}
\label{sec:objectives}

In the WAN, a far leader adds a wide-area round trip to every commit, while in a healthy condition every action achieves nearly the same throughput (Table~\ref{tab:conditions}). The WAN therefore has two objectives, throughput and consensus latency, and its action space adds \TOAW (\S\ref{sec:policies}). The LAN's action space omits \TOAW: on a LAN every replica has nearly the same predicted consensus latency, so \TOAW behaves like \TORR and would only add exploration cost. Throughput remains the primary objective, and latency decides only among actions whose throughputs tie.

To combine the two objectives, the agent follows Thompson sampling with auxiliary constraints~\cite{daulton}: it keeps the actions whose drawn throughput is within a fraction $\alpha$ of a reference and selects the one with the lowest drawn latency. Daulton et al.~\cite{daulton} use a fixed baseline action as the reference, but no fixed action is safe under all our conditions, so our reference is the highest throughput draw. The latency model works on log-latency, since latency spans more than an order of magnitude, from milliseconds under a near leader to half a second under network delay. At each decision, the agent independently draws a throughput $\tilde{\tau}_a$ and a latency $\tilde{\ell}_a$ for every action and selects
\[
  F = \{\, a : \tilde{\tau}_a \ge (1 - \alpha) \max_b \tilde{\tau}_b \,\}, \qquad
  a_{g+1} = \operatorname*{arg\,min}_{a \in F} \tilde{\ell}_a.
\]
The action with the highest throughput draw is always in $F$, so $F$ is never empty, and actions whose throughputs tie within $\alpha$ ($\alpha = 0.05$ in our deployment) are distinguished by latency.

\section{Evaluation}
\label{sec:eval}

Our evaluation answers the following questions:
\begin{itemize}[leftmargin=2em]
  \item[(1)] Is GP-TS the right learning algorithm for \sys, or would another adapt better? (\S\ref{sec:eval-learners})
  \item[(2)] How does \sys compare with fixed actions as conditions change, and how quickly does it converge after each change? (\S\ref{sec:eval-lan})
  \item[(3)] How does \sys perform in a wide-area network? (\S\ref{sec:eval-wan})
  \item[(4)] Does \sys run unchanged on another replication protocol and still learn the best actions? (\S\ref{sec:eval-portability})
  \item[(5)] How robust is \sys to data poisoning, where Byzantine replicas report false measurements? (\S\ref{sec:eval-poisoning})
  \item[(6)] How does \sys scale with the number of replicas, and how much does an action switch cost? (\S\ref{sec:eval-scalability})
\end{itemize}

\subsection{Experimental Setup}
\label{sec:eval-setup}

We implement a prototype of \sys in Go and Python. Our implementation is publicly available.\footnote{\url{https://github.com/SeeMoReLab/Adaptive-LeaderManagement}} Replicas communicate over gRPC, and every message is signed with Ed25519. The replication, leader-management and coordination layers run in a single Go process per replica; the replication layer is our own implementation of PBFT and its linear variant. The learning agent runs beside each replica as a separate Python process, to use Python's machine-learning ecosystem. All experiments run on xl170 machines in the Utah cluster of CloudLab~\cite{duplyakin2019design}, each with a 10-core Intel Xeon E5-2640 v4 CPU at 2.4\,GHz and 64\,GB of RAM, connected by a 25\,Gbps network. Each replica runs on its own machine, and clients run on separate machines, one in the LAN and two in the WAN. We emulate the WAN on the same cluster with Linux netem.

Unless specified otherwise, we use $n = 7$ replicas. The workload is SmallBank's SendPayment transaction over 100,000 customers, each with a checking and a savings account. Clients offer 8,150 transactions per second, just below saturation, and do not retry requests; in the WAN, each client offers half of the load. At most 2,000 requests (40 batches of 50) are in flight. The trigger parameters are those of \S\ref{sec:motivation}: $d = 150$\,ms in the LAN and $200$\,ms in the WAN, and $T = 10$\,s. THR checks the leader's throughput every second, against a bar that starts at $b = 0.91$ of the best throughput among the last $n$ views and rises by 1\% at each check the leader passes.

\noindent\textbf{Conditions.} We use the conditions of \S\ref{sec:motivation}. In the healthy condition (H), no replica is faulty. Under proposal delay (PD), $f = 2$ replicas ($r_1$ and $r_2$) send at most one proposal every 100\,ms whenever they lead. Network delay (ND) adds 170\,ms to every message. Network delay with crashes (NDC) adds $f$ crashed replicas ($r_3$ and $r_5$) to ND. Under the targeted attack (TA), an external adversary attacks the leader. It can attack $f$ replicas at a time, and moving an attack to another replica takes 3\,s. We emulate the effect of the attack by slowing an attacked leader to 10 proposals per second. The adversary learns the current leader as clients do. Under RR, whose order is public, it keeps one attack on the current leader and moves the other to the next leader in advance; under EL, it can move an attack only after a new leader is elected. In the wide-area deployment (WAN), replicas $r_1$ and $r_2$ and one client run at a far site, 24\,ms one way from the other five replicas and the second client. A \emph{sequence} is a series of \emph{blocks}, each running one condition for 100 generations of 75\,s (about 2\,h) at $n = 7$; the condition changes at the generation switch after the 100th generation.

\noindent\textbf{Baselines.} Each fixed-action baseline runs one action through the same sequence. A baseline also performs a generation switch when the condition changes, although its action stays the same, so every block starts from the same state under every action (e.g., with $r_1$ leading under RR). This costs only tens of milliseconds per block, so it does not penalize the baseline. \sys switches every 75\,s, and its measured throughput and latency include the cost of every switch.

\noindent\textbf{Best actions.} To find each condition's best actions, we use the \emph{single-condition runs} of Table~\ref{tab:conditions}: one fixed action under one condition, in place from the start. A condition's \emph{best set} contains every action within 5\% of the highest mean throughput. They give the best sets and the reference for regret (\S\ref{sec:eval-learners}) and convergence (\S\ref{sec:eval-lan}). We repeat them on the linear protocol (\S\ref{sec:eval-portability}) and at $n = 10$ and $n = 13$ replicas (\S\ref{sec:eval-scalability}) for the corresponding experiments.

\subsection{Choice of Learner}
\label{sec:eval-learners}

Our first experiment compares GP-TS (\S\ref{sec:learning}) with other learners; every later experiment uses the learner it selects. Learners differ in whether they use the state, whether they model each action's reward or learn a policy over the actions, and how they explore. Since a live run of a nine-block sequence takes 18.75\,h, we compare twelve learners in simulation and run six of them live to check that the simulation ranks them as the live system does.

The simulation uses sequence A (PD{$\rightarrow$}ND{$\rightarrow$}NDC{$\rightarrow$}TA{$\rightarrow$}PD{$\rightarrow$} ND{$\rightarrow$}NDC{$\rightarrow$}TA{$\rightarrow$}H) and five other orders of the same nine blocks, B to F, with six seeds each. It replays measured data: for each condition and action, it holds the state and the reward of 30 generations, recorded in separate runs with that action fixed, as the replicas derive them from the agreed report sets. In each simulated generation, the learner sees the state of a recorded generation of the current condition under its previous action, picks an action, and receives the reward of a recorded generation of the condition under that action. A learner's \emph{regret} is the throughput it gives up in a block, as a fraction of the throughput of the condition's best action in the single-condition runs, averaged over the nine blocks (Table~\ref{tab:learners-merged}).

\begin{table}[t]
\centering\small
\caption{Regret (\%) of each learner per sequence, in simulation and live. Lower is better.}
\label{tab:learners-merged}
\setlength{\tabcolsep}{3pt}
\resizebox{\columnwidth}{!}{%
\begin{tabular}{@{}l rrrrrr r rr@{}}
\toprule
 & \multicolumn{7}{c}{Simulation} & \multicolumn{2}{c}{Live} \\
\cmidrule(lr){2-8}\cmidrule(l){9-10}
Learner & A & B & C & D & E & F & Mean & A & D \\
\midrule
\multicolumn{10}{l}{\textit{Multi-armed bandits}} \\
Thompson sampling ~\cite{agrawal2017near} & 34.6 & 41.4 & 41.6 & 20.6 & 26.8 & 27.8 & 32.1 & -- & -- \\
UCB1 ~\cite{auer2002finite} & 23.2 & 22.3 & 21.9 & 24.6 & 26.7 & 26.0 & 24.1 & -- & -- \\
Sliding-window UCB ~\cite{garivier2011upper} & 16.2 & 15.3 & 15.6 & 14.8 & 15.0 & 14.4 & 15.2 & -- & -- \\
Discounted TS ~\cite{qi2025thompson} & 11.3 & 10.5 & 11.2 & 11.5 & 9.7 & 9.2 & 10.6 & -- & -- \\
\midrule
\multicolumn{10}{l}{\textit{Contextual bandits}} \\
Random Forest-TS ~\cite{osband2015bootstrapped} & 6.2 & 4.9 & 5.2 & 22.0 & 20.1 & 11.2 & 11.6 & 6.8 & 20.6 \\
GP-TS ~\cite{kernelts} & \textbf{3.6} & \textbf{4.1} & \textbf{3.7} & \textbf{4.0} & \textbf{3.5} & \textbf{4.5} & \textbf{3.9} & \textbf{4.0} & \textbf{5.1} \\
$\epsilon$-greedy GP ~\cite{sutton1998reinforcement} & 7.4 & 8.8 & 9.2 & 8.5 & 8.1 & 8.3 & 8.4 & 8.9 & 9.9 \\
LinUCB ~\cite{linucb} & 14.8 & 8.0 & 9.9 & 11.9 & 4.9 & 20.2 & 11.6 & 16.2 & 20.7 \\
LinTS ~\cite{agrawal2013thompson} & 15.2 & 9.1 & 9.1 & 12.0 & 11.2 & 32.2 & 14.8 & 16.0 & 11.5 \\
REINFORCE  ~\cite{williams1992simple, sutton1998reinforcement} & 33.9 & 36.8 & 36.1 & 33.0 & 33.1 & 36.1 & 34.8 & -- & -- \\
\midrule
\multicolumn{10}{l}{\textit{Multi-step RL}} \\
PPO~\cite{schulman2017proximal} & 33.8 & 39.4 & 38.8 & 31.7 & 35.0 & 38.2 & 36.1 & 32.0 & 28.3 \\
Q-learning ~\cite{watkins1992q} & 10.5 & 12.4 & 11.3 & 10.0 & 11.4 & 12.1 & 11.3 & -- & -- \\
\midrule
Random arm & 44.2 & 43.0 & 43.1 & 43.4 & 43.8 & 42.7 & 43.4 & -- & -- \\
\bottomrule
\end{tabular}}
\end{table}

Two factors determine a learner's regret. The first is the state: without it, a learner cannot tell conditions apart. Thompson sampling and UCB1 learn a single ranking of the actions for the whole sequence (24.1--32.1\%), and sliding-window UCB and discounted TS forget old rewards and relearn after every change (10.6--15.2\%). GP-TS uses the state and has the lowest regret on every sequence (3.6--4.5\%). The second, among learners that use the state, is how they turn records into a choice. A linear model cannot fit the throughput, which is not linear in the state (LinUCB and LinTS, 11.6--14.8\%). $\epsilon$-greedy explores at a fixed rate regardless of what it knows, so its random picks cost every block (8.4\%), whereas Thompson sampling's exploration fades where records accumulate and returns when a new condition appears. Learning a policy instead of each action's reward needs more decisions than a sequence offers (REINFORCE and PPO, 34.8--36.1\%), and neither multi-step learner approaches GP-TS (Q-learning, 11.3\%).

We run six learners live on the LAN, chosen because they represent different reward models, different exploration strategies and, with PPO, multi-step learning: GP-TS, $\epsilon$-greedy GP, RF-TS, LinTS, LinUCB and PPO. Each chooses among the five LAN actions. We run them on sequence A and on sequence D (NDC{$\rightarrow$}PD{$\rightarrow$}ND{$\rightarrow$}TA{$\rightarrow$}H {$\rightarrow$}NDC{$\rightarrow$}PD{$\rightarrow$}ND{$\rightarrow$}TA), which tests for premature convergence: it opens with NDC, whose best action, \PERE, also has the highest average share across the LAN faults, so a learner that settles on \PERE early may keep running it where another action is better. GP-TS again has the lowest regret, 4.0\% on A and 5.1\% on D, against 6.8--32.0\% for the others (live columns of Table~\ref{tab:learners-merged}). As in simulation, PPO has the highest regret, and GP-TS is within 0.4 points of its simulated regret on A and 1.1 on D. We therefore use GP-TS.

\subsection{Adaptivity Under Changing Conditions}
\label{sec:eval-lan}

\begin{figure}[t]
  \centering
  \includegraphics[width=\columnwidth]{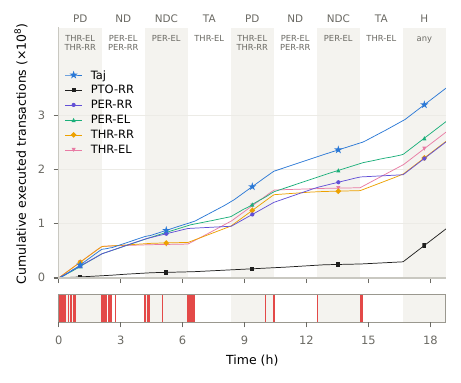}
  \caption{Adaptivity of \sys on the LAN. Top: cumulative transactions executed by \sys and
  the five fixed actions. Bottom: generations in which \sys runs an action outside the
  best set.}
  \label{fig:eval-lan}
\end{figure}

We next evaluate how \sys adapts as conditions change on the LAN, running sequence A. \sys chooses among the five LAN actions, and we compare it with each of them as a fixed action.

Figure~\ref{fig:eval-lan} (top) plots the cumulative transactions each run executes, and labels each block with the condition's best set. Over the 18.75\,h sequence, \sys executes 351\,M transactions: 21.4\% more than the best fixed action, \PERE (289\,M), and 287.7\% more than the worst, \TORR (90\,M). \sys wins because it learns to select from each condition's best set, whereas each fixed action wins only the conditions its trigger and policy suit. \PERE is the best fixed action because it wins both network-delay conditions and never collapses completely. Under ND, PER's conservative 10\,s tenure is far above the delay, giving each leader time to execute requests. Under NDC, EL never elects a replica that does not announce its candidacy, so the crashed replicas never lead. Under PD and TA, \PERE's slope dips but never flattens. Under PD, the malicious replicas still lead about two of every seven tenures, each for a full tenure. Under TA, EL keeps the next leader unknown until it is elected, but the 10\,s tenure is far longer than the 3\,s the adversary needs to retarget, so each leader is attacked for most of its tenure. \THRE wins TA: THR replaces an attacked leader quickly, and EL keeps each successor unpredictable, so the adversary spends most of its time retargeting. \TORR's slope stays nearly flat in every fault block: under PD, its deadline keeps a malicious leader that is slow but live, and under ND and NDC, its aggressive deadline causes view change after view change before any leader makes progress. \sys achieves 85.7--93.9\% of the best fixed action's throughput on the first visit to each faulty condition, 95.2--98.6\% on the second, and 99.7\% in the healthy block, as it learns the mapping from condition to best action.

Figure~\ref{fig:eval-lan} (bottom) marks each generation in which \sys runs an action outside the condition's best set. We say \sys has \emph{converged} after a condition change once it runs actions from the best set for five consecutive generations, and count the generations from the change to the first of them. On first visits, \sys converges in 17 generations under PD, 25 under ND, 12 under NDC and 17 under TA (median 17). This follows from Thompson sampling's exploration. When a condition first appears, its state lies away from the data, every action's draw is wide, and \sys tries actions again. As records accumulate, the draws narrow around each action's mean, and in the later part of each first visit, \sys selects from the best set. On revisits, the condition's records already exist, so \sys exploits them from the start and converges in 1, 2, 4 and 8 generations (median 3). Some exploration remains where an action's records are still thin.

\subsection{Adaptivity in the WAN}
\label{sec:eval-wan}

\begin{figure}[t]
  \centering
  \includegraphics[width=\columnwidth]{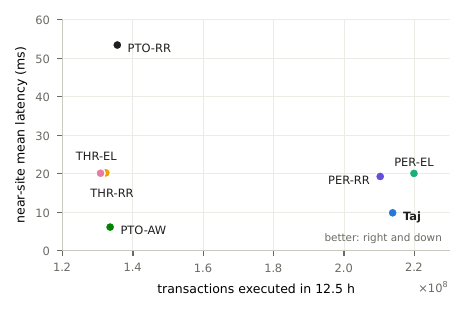}
  \caption{Adaptivity of \sys in the WAN: transactions executed by \sys and the six fixed
  actions against near-site latency in the healthy blocks.}
  \label{fig:eval-wan-scatter}
\end{figure}

\begin{figure}[t]
  \centering
  \includegraphics[width=\columnwidth]{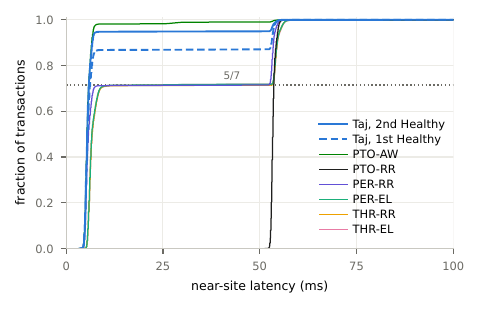}
  \caption{Distribution of near-site latency in the WAN healthy blocks, for each fixed action
  over both blocks and for \sys in each.}
  \label{fig:eval-wan-cdf}
\end{figure}

\begin{figure*}[t]
  \centering
  \includegraphics[width=\textwidth]{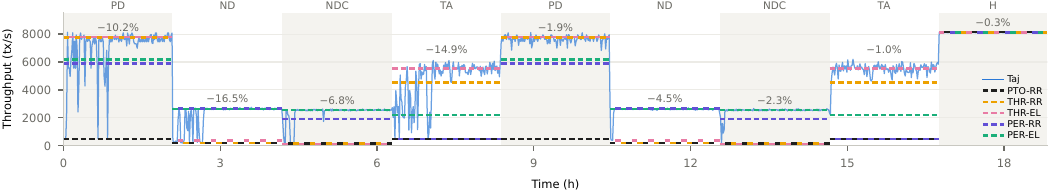}
  \caption{Throughput of \sys over time on the linear replication protocol, against each fixed
  action in every block (dashed; alternating colors where actions overlap). Numbers: \sys's
  throughput relative to the best action of the block.}
  \label{fig:eval-portability}
\end{figure*}

On the LAN, client latency does not depend on the leader's location, so we focus on throughput. In the WAN, it does, so \sys must optimize both. We run six blocks, H{$\rightarrow$}ND{$\rightarrow$}NDC{$\rightarrow$}H{$\rightarrow$}ND{$\rightarrow$}NDC, in the WAN deployment of \S\ref{sec:motivation}. \sys chooses among the five LAN actions and \TOAW, and we compare it with the six fixed actions.

Figure~\ref{fig:eval-wan-scatter} shows, for each run, the transactions executed over the six blocks against the mean latency of near-site clients over the two healthy blocks. Over the 12.5\,h sequence, \sys executes 214\,M transactions, close to the two best fixed actions: 2.8\% fewer than \PERE and 1.7\% more than \PERRR. Yet its near-site clients observe a mean latency of 9.9\,ms, about half of \PERE's 20.1\,ms and \PERRR's 19.3\,ms. \TOAW has the lowest latency, 6.2\,ms, but executes only 134\,M transactions; \sys executes 60.1\% more. Far-site clients observe about 53\,ms under every action: a client waits for $f{+}1 = 3$ replies and the far site holds only two replicas, so every far-site request crosses the wide-area link regardless of the leader.

In the healthy blocks, the fixed actions tie on throughput, so latency separates them. \TOAW keeps the leader at the near site (6.2\,ms). The periodic and throughput actions rotate leadership through all seven replicas, so a far replica leads about two of every seven tenures (19.3--20.2\,ms), and under \TORR, $r_1$ leads from the far site for the whole block (53.4\,ms). \sys converges to \TOAW because of how it combines the two objectives (\S\ref{sec:objectives}). Among the actions whose throughput draw is within 5\% of the highest, it runs the one with the lowest latency draw. Because the throughput draws tie, the latency draws decide, and as \TOAW's latency records accumulate, its latency draws stay the lowest. Figure~\ref{fig:eval-wan-cdf} shows this progression. In the first healthy block, \sys explores every action, and the rotating actions and \TORR place the leader at the far site, so 13.0\% of near-site transactions take 50\,ms or more (dashed). In the second, it converges to \TOAW, and that share falls to 5.1\% (solid): \sys keeps improving as it sees a condition again. Under ND and NDC, as on the LAN, \sys converges to the best fixed action of each condition (\PERRR or \PERE under ND, \PERE under NDC) and matches their throughput. \TOAW loses throughput there, as \TORR does, because its aggressive 200\,ms progress timeout replaces correct leaders before they commit. \sys's 2.8\% gap to \PERE comes from exploration in the first ND and NDC blocks.

\subsection{Portability Across Replication Protocols}
\label{sec:eval-portability}

We next replace PBFT with its linear variant (\S\ref{sec:protocol-req}), leaving the leader-management layer unchanged, and set the progress timeout to 200\,ms by the calibration rule of \S\ref{sec:triggers}. We run \sys on the LAN through sequence A and compare it with single-condition runs of the five actions on this protocol.

Figure~\ref{fig:eval-portability} shows \sys's throughput over time against the level of each fixed action in every block. The best actions are the same as on PBFT, and no other action becomes best: the THR actions under PD, the PER actions under ND, \PERE under NDC, \THRE under TA, and every action in the healthy block. \sys converges to a best action in both visits to every condition. On revisits, it stays within 1.0--4.5\% of the best action (1.9\% under PD, 4.5\% under ND, 2.3\% under NDC and 1.0\% under TA), and within 0.3\% in the healthy block. On first visits, it gives up 6.8--16.5\% while it explores. \sys exceeds \TORR's throughput by 846--1,440\% in every fault block.

The protocol does change what the agent observes. Under ND and NDC, the best actions' throughput is about 26\% lower than on PBFT: \PERRR reaches 2,684\,tx/s under ND (3,665 on PBFT), and \PERE 2,557\,tx/s under NDC (3,464). Each vote now travels through the leader, adding two communication steps, and under network delay every step is slow. \sys needs no retuning: it learns the new levels from its measurements and converges as on PBFT.

\subsection{Robustness to Data Poisoning}
\label{sec:eval-poisoning}

\begin{figure}[t]
  \centering
  \includegraphics[width=\columnwidth]{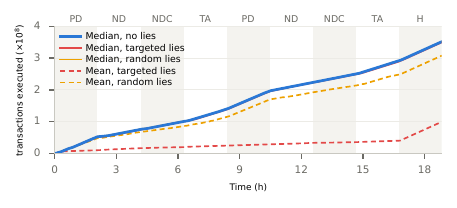}
  \caption{Cumulative transactions executed by \sys under random and targeted lies, with the
  median and the mean as the aggregation rule, and without lies.}
  \label{fig:eval-poisoning}
\end{figure}

Adaptivity gives a Byzantine replica a new way to do harm: a fixed action cannot be talked into running badly, but a learning agent can. We make the coordination leader and one other replica lie in their reports, and the coordination leader proposes a report set with their two false reports and three correct reports of its choosing, the $2f{+}1$ the set needs (\S\ref{sec:coord-protocol}). We consider two attacks. With \emph{random lies}, each false report draws every state and reward field uniformly between zero and five times the highest correct value. With \emph{targeted lies}, the false reports report a throughput of five times the offered load whenever one of the condition's worst actions runs, and zero otherwise. Under ND, for instance, they reward \TORR, \THRRR and \THRE, whose throughput collapses, and report zero for the periodic actions. We run \sys on the LAN through sequence A under each attack, once with the median and once with the mean as the aggregation rule, and compare each run with a run without lies.

Figure~\ref{fig:eval-poisoning} shows that with the median, \sys stays within 0.4\% of the run without lies under both attacks. The median holds up because it lies between two correct values for every field of the state and the reward, so the false reports can move it only within the range of the correct ones. The mean has no such bound. With targeted lies, the mean gives the worst actions a reward above any action's true throughput, so the agents converge to them in every fault block and the run executes 71.5\% fewer transactions. Random lies do less harm because they are not aimed: on average, they inflate every action's reward by the same factor, so the ranking of actions holds. The agents still tell good actions from bad but explore more and settle less, and the run executes 12.3\% fewer transactions. Both attacks thus show why \sys aggregates with the median.

\subsection{Scalability and Overhead}
\label{sec:eval-scalability}

\begin{figure}[t]
  \centering
  \includegraphics[width=\columnwidth]{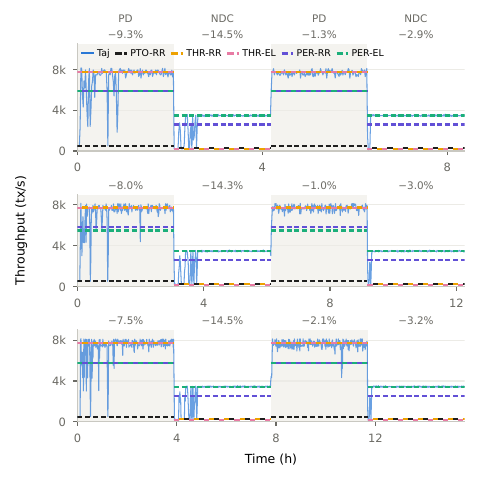}
  \caption{Throughput of \sys at 7, 10 and 13 replicas (top to bottom), against each fixed action (dashed; alternating colors where actions overlap). Numbers: \sys's throughput relative to the best action of the block.}
  \label{fig:eval-scalability}
\end{figure}

A learned leader-management layer is practical only if it neither learns worse nor costs more as the system grows. We run the LAN deployment with 7, 10 and 13 replicas and lengthen the generation with $n$, to 75, 110 and 140\,s, so that about $n$ leaders take a turn in each generation under PER (\S\ref{sec:coord-protocol}). Each size runs through four blocks of 100 generations: PD{$\rightarrow$}NDC{$\rightarrow$}PD{$\rightarrow$}NDC. The number of faulty replicas grows with $n$: $f = 2$, 3 and 4 replicas slow down their proposals under PD or crash under NDC. At each size, we report \sys's gap to the best single-condition run, \THRRR under PD and \PERE under NDC, and time each switch, from a generation's first report to the installation of the next generation's first view.

Figure~\ref{fig:eval-scalability} shows that \sys stays as close to the best fixed action at 13 replicas as at 7. On first visits, it gives up 9.3\%, 8.0\% and 7.5\% under PD at 7, 10 and 13 replicas, and 14.5\%, 14.3\% and 14.5\% under NDC, while it explores. On revisits, it stays within 1.0--3.2\% at every size: 1.3\%, 1.0\% and 2.1\% under PD, and 2.9\%, 3.0\% and 3.2\% under NDC. The number of replicas does not change what \sys has to learn: each condition has the same best actions at every size.

Table~\ref{tab:switch} breaks an action switch into report and agree, retrain and infer, and the view change to $(g{+}1, 0)$ stages. We measure it in the PD blocks with no network delay where slow replicas delay only their own proposals, so the switch time reflects the protocol. In the median, a switch takes 27.7, 31.9 and 39.6\,ms at 7, 10 and 13 replicas. Retrain and infer takes about 7\,ms at every size, since its cost depends on the number of records, not of replicas. The other two stages grow with the quorum size, as each collects and verifies a quorum of messages: report and agree from 2.9 to 5.9\,ms, and the view change from 18.0 to 25.3\,ms. In the first two stages, replication continues under the old action, so only the view change pauses it. At every size, a switch takes less than 0.04\% of a generation.

\begin{table}[t]
  \centering
  \small
  \caption{Median time of an action switch under PD (ms).}
  \label{tab:switch}
  \begin{tabular}{lrrr}
    \toprule
    Stage              & $n = 7$       & $n = 10$      & $n = 13$      \\
    \midrule
    Report and agree   & 2.9           & 4.0           & 5.9           \\
    Retrain and infer  & 6.6           & 6.7           & 7.1           \\
    Switch view change & 18.0          & 21.1          & 25.3          \\
    \midrule
    Median of totals   & \textbf{27.7} & \textbf{31.9} & \textbf{39.6} \\
    \bottomrule
  \end{tabular}
\end{table}
\section{Related Work}
\label{sec:related}

\noindent\textbf{Leader management in BFT protocols.} New triggers and policies keep appearing. Prime~\cite{amir2011prime} and RBFT~\cite{aublin2013rbft} replace a leader whose performance falls short, Prime by its turnaround time and RBFT by comparison with redundant protocol instances. Carousel~\cite{cohen2022aware}, DiemBFT~\cite{team2021diembft}, Shoal~\cite{spiegelman2024shoal}, HammerHead~\cite{tsimos2024hammerhead} and ABSE~\cite{liu2025abse} favor replicas by their recent contribution to progress. Prosecutor~\cite{zhang2021prosecutor} and PrestigeBFT~\cite{zhang2024prestigebft} let any replica campaign for leadership, as in Raft~\cite{ongaro2014search}, but a candidate must first solve a hash puzzle whose difficulty grows with the view changes it starts and shrinks as it contributes to replication. Autopilot~\cite{chen2026autopilot} learns protocol parameters and BALLAST~\cite{wang2025ballast} tunes Raft's election timeout with a contextual bandit. ISS~\cite{stathakopoulou2022state} makes leader selection a pluggable policy that all replicas evaluate at every epoch, but one policy is chosen at deployment. Each of these protocols fixes its trigger and policy before it runs. \sys does not design a new one; like ISS, it makes the policy a replaceable component, and the trigger too, so new ones that fit its interfaces can be added, and the agent learns when each performs best.

\noindent\textbf{Adaptive BFT systems.} These systems switch the whole protocol: Abstract~\cite{guerraoui2010next,aublin2015next} in a predefined order, {\sc Adapt}~\cite{bahsoun2015making} with a supervised model, and BFTBrain~\cite{wu2025bftbrain,wu2024towardsbft} with a contextual bandit at every replica. AdaChain~\cite{wu2022adachain,wu2024towards} learns which transaction processing paradigm to run. Each protocol they switch between has its own fixed trigger and policy. OptiLog~\cite{gogada2026optilog} and Beware~\cite{chotkan2026robust} reassign replica roles, and Beware also vote weights, from latency measurements that resist falsified reports; they target wide-area latency, whereas \sys also decides when to replace the leader. \sys is complementary: it adapts leader management inside a protocol, so each protocol they switch between could also adapt its leader management.

\noindent\textbf{Learned database tuning.} OtterTune~\cite{vanaken2017ottertune}, CDBTune~\cite{zhang2019cdbtune}, and QTune~\cite{li2019qtune} tune configuration knobs, and LlamaTune~\cite{kanellis2022llamatune} does so with fewer workload runs; experimental studies compare their optimizers~\cite{zhang2022facilitating} and show that measurement issues in production limit their benefit~\cite{van2021inquiry}. OnlineTune~\cite{zhang2022onlinetune} tunes a live database as its workload changes, Marlin~\cite{mehta2025adaptive,mehta2023towards} adapts data resharding, and Neo~\cite{marcus2019neo} and Bao~\cite{marcus2021bao} learn query optimization, the latter with Thompson sampling. \sys brings this kind of online learning to leader management in BFT replication, where the learners themselves may be Byzantine.
\section{Conclusion}
\label{sec:conc}

We presented \sys, which adapts both when to replace the leader of a BFT protocol and which replica leads next, behind a narrow interface that different replication protocols can use unchanged. Its coordination layer lets replicas agree on performance reports and, without a central coordinator, derive the same next action, even when Byzantine replicas report false measurements. \sys preserves the safety and liveness of the replication protocol as it switches actions. Our evaluation shows that \sys adapts to changing faults and attacks in local- and wide-area deployments and outperforms every fixed action: in throughput on the LAN, and in latency on the WAN, where throughputs are comparable.

\balance

\bibliographystyle{ACM-Reference-Format}
\bibliography{_blockchain,_learning,_system,_privacy,_extra}

\end{document}